\documentclass[11pt,letterpaper]{article}
\usepackage[T1]{fontenc}
\usepackage[utf8]{inputenc}
\usepackage{lmodern}
\usepackage[margin=1in]{geometry}
\usepackage{amsmath,amssymb,amsthm}
\usepackage[colorlinks=true,linkcolor=blue,citecolor=blue,urlcolor=blue]{hyperref}
\usepackage{enumitem}
\usepackage{float}
\floatstyle{ruled}
\newfloat{algorithm}{htbp}{loa}
\floatname{algorithm}{Algorithm}
\usepackage{needspace}
\newtheorem{theorem}{Theorem}[section]
\newtheorem{lemma}[theorem]{Lemma}
\theoremstyle{definition}

\newcommand{\ALG}{\operatorname{ALG}}
\newcommand{\OPT}{\operatorname{OPT}}
\title{Better Approximation algorithms for the Unit-supply Generalized Bin Covering Problem}
\author{Guochuan Zhang$^1$, Yifan Zhao$^1$\\[1ex]
\small $^1$College of Computer Science and Technology, Zhejiang University, Hangzhou, China\\
\small\href{mailto:zgc@zju.edu.cn}{\texttt{zgc@zju.edu.cn}}\quad
\href{mailto:22621012@zju.edu.cn}{\texttt{22621012@zju.edu.cn}}}
\date{}
\begin{document} 
\maketitle
\begin{abstract}
We study the Unit-supply Generalized Bin Covering Problem. Given a set of bin types and a set of items, each bin has a capacity and a profit, and each item has a size. The goal is to assign each item to at most one bin to maximize the total profit of the bins whose capacities are covered by their assigned items. Unit supply means that each bin type is available only once, in contrast to the unbounded-supply model. The best known approximation ratio is $1/5$. In this paper, we give a $(1/2-\epsilon)$-approximation algorithm for any constant $\epsilon>0$, almost matching the $(1/2+\epsilon)$ inapproximability bound assuming $P \neq NP$. We also present an asymptotic $PTAS$ whose additive loss is $O(\epsilon^{-3})$ times the maximum bin profit.
\end{abstract}

\section{Introduction}\label{sec:s1}

In the Generalized Bin Covering Problem(GBC) model, if we constrain each bin type has the same capacity and the same profit, in which unit supply and unbounded supply is equivalent, it is Classical Bin Covering Problem. Classical Bin Covering Problem admits an $AFPTAS$~\cite{jansen2003afptas}.

If the capacities of bin type can vary but their profit must proportional to capacity, it is Variable-Sized Bin Covering Problem. Variable-Sized Bin Covering Problem has a tight $4/9$-approximation guarantee under unit supply and an $AFPTAS$ under infinite supply~\cite{hellwig2012generalized}.

The Unit-supply Generalized Bin Covering Problem studied here allows both capacities and profits to vary, and each bin type is available only once.

Formally, an instance consists of a set $B$ of $m$ bins and a set $I=\{a_1,\ldots,a_n\}$ of $n$ items. Each bin $b\in B$ has a nonnegative capacity $c(b)$ and a nonnegative profit $p(b)$, and each item $a\in I$ has a nonnegative size $s(a)$. Zero-size items may be removed. Every positive-profit bin of zero capacity is covered without using an item and may then be removed after adding its profit to the objective. Hence all capacities and item sizes may be assumed positive in the algorithms and proofs below. A feasible assignment is a family of pairwise disjoint subsets $I(b_1),I(b_2),\ldots,I(b_m)\subseteq I$. For every $j\in \{ 1, 2, 3, \cdots, m\}$, define
\[
y(b_j)=
\begin{cases}
1, & \displaystyle\sum_{a\in I(b_j)}s(a)\geq c(b_j),\\
0, & \text{otherwise}.
\end{cases}
\]
The objective is to find a feasible assignment maximizing the total profit of the covered bins, namely 

\[
\sum_{j=1}^m y(b_j)p(b_j)
\].

Multicontainer packing and covering models have been used to represent task and resource allocation in multi-agent and distributed systems~\cite{fukunaga2007bin}. In cloud computing and distributed systems, items can represent indivisible blocks of processor time, GPU slots, bandwidth reservations, or energy budgets, while bins represent one-time jobs or service requests. A job produces value only after the aggregate resource assigned to it reaches a minimum requirement. Different service-level commitments and priorities naturally lead to heterogeneous demands and profits, and unit supply reflects that each listed job can be admitted at most once. In this interpretation, GBC jointly selects the jobs to activate and assigns the available, nonreusable resource blocks so as to maximize the total value of completed work.

The same abstraction arises in production planning and scheduling; related models of the Bin Covering Problem have also been used for machine fueling and human-resource allocation~\cite{csirik2010sum}. Items may represent lots of raw material, machine-time blocks, worker shifts, or batches of energy, whereas bins represent production orders, processing batches, or maintenance tasks. Each order requires a minimum total input and yields a fixed revenue or priority value only when that requirement is met; an incomplete order consumes resources without earning its completion value. Thus, order selection, staffing, machine scheduling, and energy allocation can be viewed within a common GBC model. Unit supply captures the fact that every order or task is an individual opportunity that can be completed at most once.

At a stylized level, the same threshold-reward mechanism also appears in the design of combat and resource-allocation mechanics in gaming theory. Within a fixed combat window or turn, attacks, abilities, cards, and damage effects form a limited collection of resources, while enemy units or objectives have health thresholds and strategic values that are realized only when sufficient damage is assigned to defeat them. In \emph{League of Legends}, a team must distribute its limited attacks and cooldowns among champions, structures, and neutral objectives of different durability and strategic importance. In \emph{Hearthstone}, each minion can ordinarily attack at most once per turn, and attacks and damage effects must be allocated among opposing minions and the enemy hero; defeating a target requires its remaining health to be met and may yield a target-dependent strategic benefit. GBC isolates the resulting tradeoff among concentrating resources to cross a threshold, avoiding unproductive over-allocation, and forgoing competing targets. Targeting restrictions, repeated actions, and multidimensional combat attributes lie beyond the basic model and motivate natural extensions.

Hellwig and Souza gave a $1/5$-approximation algorithm for the Unit-supply Generalized Bin Covering Problem and proved that no $(1/2+\epsilon)$-approximation can be achieved for any constant $\epsilon>0$ unless $\mathcal P=\mathcal{NP}$~\cite{hellwig2012generalized}. However, whether an absolute approximation guarantee strictly better than $1/5$ or an additive asymptotic approximation scheme could be obtained has remained open.

\subsection{Our contributions}\label{sec:s1-1}

\paragraph{A $(1/2-\epsilon)$-approximation.}
Our first algorithm improves the previous $1/5$ guarantee to $(1/2-\epsilon)$. After guessing the optimal value and geometrically rounding profits, it guesses a profit distribution from polynomially many possibilities; a correct guess contains a jointly coverable candidate obtaining at least $(1-O(\epsilon))$ fraction of the original optimal profit. The Double-Decrease Covering algorithm sorts bins by capacity and items by size, partitions the bins into odd and even positions, and proves that either parity class can be covered whenever the full candidate is jointly coverable. Selecting the more profitable class preserves at least half of the candidate value. This algorithm bypasses the predecessor's singular-versus-regular decomposition and requires no feasibility test for guessed candidates.

\begin{theorem}\label{theorem:1}
For any constant $\epsilon>0$, there is a $(1/2-\epsilon)$-approximation algorithm for the Unit-supply Generalized Bin Covering Problem with running time $m^{O(\epsilon^{-2})}\operatorname{poly}(L)$, where $L$ is the input encoding length.
\end{theorem}

The $(1/2 - \epsilon)$ ratio almost matches this hardness bound $(1/2 + \epsilon)$.

\paragraph{An additive asymptotic scheme.}
Our second algorithm is $APTAS$, whose additive lose is at most constant number of maximum profit of single bin. Sharing the guessing steps with the first algorithm, it harmonically groups capacities into $O(1/\epsilon)$ types per profit level and discards one type so that capacities can be rounded while joint coverability is preserved. A global configuration LP models the retained instance and its dual pricing problem is the Minimum Knapsack Problem, whose $FPTAS$ provides approximate separation and a polynomial-support fractional solution. Local LPs then produce integral configuration multiplicities, while one global bipartite matching assigns distinct original items across all profit levels and prevents item reuse. The additive loss depends on $P_{\max}$ rather than on the number of profit levels, which is the main reason the scheme approaches a multiplicative guarantee when no bin dominates $\OPT$.

\begin{theorem}\label{theorem:2}
For any fixed $0<\epsilon<1$, there is an algorithm for the Unit-supply Generalized Bin Covering Problem that returns a feasible solution satisfying
\[
\ALG\geq(1-\epsilon)\OPT-O(\epsilon^{-3})P_{\max}.
\]
with running time $(n+m)^{O(\epsilon^{-2})}\operatorname{poly}(L)$, where $\ALG$ is the profit of the solution our algorithm returns, $\OPT$ is the profit of optimal solution, $P_{\max}$ is the largest bin profit, and $L$ is the input length.
\end{theorem}

\subsection{Related work}\label{sec:s1-2}

The Classical Bin Covering Problem has been widely studied Assmann, Johnson, Kleitman, and Leung~\cite{assmann1984dual} initiated its offline study, established NP-hardness, and obtained a $1/2$-approximation together with algorithms having asymptotic profit ratios $2/3$ and $3/4$. Csirik, Frenk, Labb\'e, and Zhang~\cite{csirik1999two} later recovered the latter asymptotic guarantees with simpler algorithms. Csirik, Johnson, and Kenyon~\cite{csirik2001better} gave the first asymptotic polynomial-time approximation scheme ($APTAS$), based on a configuration LP and rounding, and Jansen and Solis-Oba~\cite{jansen2003afptas} developed an asymptotic fully polynomial-time approximation scheme ($AFPTAS$).

The Variable-Sized Bin Covering Problem is a natural variant of Classical Bin Covering Problem. Woeginger and Zhang~\cite{woeginger1999optimal} characterized the optimal online ratio for every fixed finite set of bin sizes in the infinite-supply model. Hellwig and Souza~\cite{hellwig2012generalized} proved that Next Fit Decreasing has a tight $4/9$ profit guarantee under unit supply and obtained an $AFPTAS$ under infinite supply. They also claimed that an $APTAS$ with at most constant profit lost is impossible under unit supply unless $\mathcal P=\mathcal{NP}$, which is Compatible with our second $APTAS$ algorithm, whose additive lost is constant number of biggest profit.

\[
\ALG\geq(1-\epsilon)\OPT-C_\epsilon,
\]
where $C_\epsilon$ may depend on $\epsilon$ but is independent of the input, including $P_{\max}$. In this paper, our $APTAS$ allows an additive loss proportional to the maximum bin profit:
\[
\ALG\geq(1-\epsilon)\OPT-D_\epsilon P_{\max},
\]
where $D_\epsilon=O(\epsilon^{-3})$ depends only on $\epsilon$, as stated in Theorem~\ref{theorem:2}. Thus, for fixed $\epsilon$, their additive loss is bounded by a constant, whereas ours can grow with $P_{\max}$. The two results therefore do not conflict.

Hellwig and Souza~\cite{hellwig2012generalized} further introduced the Generalized Bin Covering Problem (GBC) with arbitrary bin demands and profits and gave the first constant guarantee for the unit-supply model: a $1/5$-approximation. Their algorithm exactly handles bins covered by a single large item using maximum-weight matching. For the remaining bins, it solves a splittable relaxation and applies two transformations, each losing a factor of two; if the singular and regular parts of the optimum have profits $x$ and $y$, the two candidates have values at least $x$ and $y/4$, and hence their maximum is at least $(x+y)/5$. They also established that no $(1/2+\delta)$-approximation exists for any constant $\delta>0$ unless $\mathcal P=\mathcal{NP}$. To the best of our knowledge, the $1/5$ ratio was the strongest previous polynomial-time guarantee for the exact unit-supply GBC model.

The Minimum Knapsack Problem, also called Covering Knapsack, asking for a minimum-cost subset whose total size reaches a prescribed demand, is a related problem of GBC. Pruhs and Woeginger~\cite{pruhs2007subset} gave a generic approximation-scheme framework for subset-selection problems that yields an $FPTAS$ for the Minimum Knapsack Problem, and Bentz and Le Bodic~\cite{bentz-lebodic-2016} improved its running time to $O(n^3/\epsilon)$. In our global configuration LP, the Minimum Knapsack Problem is the oracle problem. We use its $FPTAS$ for approximate separation, obtaining either a genuinely violated dual constraint or a feasible dual after scaling the item-price variables.Carr, Fleischer, Leung, and Phillips~\cite{carr2000strengthening} introduced such inequalities to strengthen natural relaxations for capacitated covering, and Carnes and Shmoys~\cite{carnes2008primaldual} developed primal-dual algorithms based on them.

There are some differences between knapsack-wise covering problem and bin-wise covering problem. Knapsack covering minimizes the cost of a subset of items meeting a prescribed demand, whereas bin covering assigns disjoint subsets of a shared item supply to multiple bins to maximize the number or total profit of covered bins.

There are many variants of GBC. Generalized Assignment with Minimum Quantities (GAP-MQ) is a related lower-quota assignment model. Krumke and Thielen~\cite{krumke2013minimum} studied its complexity and bicriteria approximations, while Bender, Thielen, and Westphal~\cite{bender2013constant} obtained a constant-factor approximation for unit-size items. GBC and GAP-MQ are nevertheless incomparable. A used GAP-MQ bin normally has both a lower quota and an upper capacity, item sizes and profits may depend on the destination bin, and an underfilled used bin is infeasible. In GBC there is no upper capacity, each bin earns a fixed profit once its demand is reached, item sizes are bin-independent, and an underfilled bin is feasible but earns no profit.

Other variants of the Bin Covering Problem modify orthogonal aspects of the model. The Vector Bin Covering Problem replaces scalar item sizes by vectors and requires every coordinate demand to be met; Alon et al.~\cite{alon1998vectorcovering} studied online and offline approximations for this setting. The Near-Exact Bin Covering Problem additionally imposes an upper bound on the load of a covered bin, which changes approximability substantially~\cite{levin2024nearexact}. Cardinality-constrained, class-constrained and color-constrained variants restrict the permitted composition of each bundle, whereas online, advice, prediction, and migration models change the information or recourse available to the algorithm. These directions are complementary to the arbitrary-profit and unit-supply features of GBC.

Configuration LP strategy is one of the core steps of our second algorithm. To ensure completeness, we intruduce releted works of configuration LP strategy. Configuration formulations originate in the column-generation approach of Gilmore and Gomory~\cite{gilmore1961cutting} for cutting stock. Karmarkar and Karp~\cite{karmarkar1982efficient} combined a configuration LP, ellipsoid optimization, and knapsack pricing in their asymptotic scheme for the one-dimensional Bin Packing Problem. The same methodology underlies the $APTAS$ and $AFPTAS$ for the Classical Bin Covering Problem~\cite{csirik2001better,jansen2003afptas}: exponentially many configurations are represented implicitly, the dual separation problem generates useful columns, and the resulting fractional solution is rounded after grouping. General approximation frameworks for large fractional packing and covering LPs include Lagrangian-relaxation methods of Plotkin, Shmoys, and Tardos~\cite{plotkin1995fractional} and price-directive decomposition of Grigoriadis and Khachiyan~\cite{grigoriadis1996coordination}.

\subsection{Organization of the paper}\label{sec:s1-3}

Section~\ref{sec:s3} presents the $(1/2-\epsilon)$-approximation algorithm while section~\ref{sec:s4} presents the asymptotic $PTAS$. We conclude the paper in Section~\ref{sec:s5}.

\section[A (1/2 - epsilon)-approximation algorithm]{An $(1/2-\epsilon)$-approximation algorithm}\label{sec:s3}

\subsection{Guessing optimal solution value}\label{sec:s3-1}

First discard bins of nonpositive profit and bins with capacity greater than $\sum_{a\in I}s(a)$, since none of these bins is needed in an optimal solution. If no bins remain, return the empty solution.

Otherwise, let $P_{\max}$ be the largest remaining bin profit. Since every remaining bin is individually coverable,

\[
P_{\max}\leq \OPT\leq mP_{\max}.
\]

Guess a value $\mathcal O=P_{\max}(1+\epsilon)^a$ with $a\in\mathbb Z_{\geq0}$ and $\mathcal O\leq mP_{\max}$. For $0<\epsilon\leq1/2$, there are $O(\log_{1+\epsilon}m)=O(\epsilon^{-1}\log m)$ possible guesses. The largest one not exceeding $\OPT$ satisfies

\[
(1-\epsilon)\OPT\leq\frac{\OPT}{1+\epsilon}\leq\mathcal O\leq\OPT.
\]

We call such a value $\mathcal O$ a correct guess, indicating that the total profit of optimal solution is $[\mathcal O, (1 + \epsilon) \mathcal O)$.

\subsection{Rounding profits of bins and guessing}\label{sec:s3-2}

For each guess $\mathcal O$, further discard bins with profit less than $\epsilon\mathcal O/m$ or greater than $(1+\epsilon)\mathcal O$. For a correct guess, the first operation removes at most $\epsilon\mathcal O$ profit from an optimal covering, and the second removes no bin of that covering. Round each remaining bin profit down to the nearest value in the sequence

\[
\frac{\epsilon\mathcal O}{m}(1+\epsilon)^a,
\qquad a\in\mathbb Z_{\geq0}.
\]

Write $\widetilde p(b)$ for the rounded profit, so that $p(b)/(1+\epsilon)\leq\widetilde p(b)\leq p(b)$. Let $\widetilde p(B) = \sum\limits_{b \in B}\widetilde p(b)$ be the total rounded profit of a set $B$ of bins. Let $\mathcal H$ be the set of nonempty profit levels, indexed by their exponents, let $h=|\mathcal H|$, and let $P_i=\frac{\epsilon\mathcal O}{m}(1+\epsilon)^i$ for $i\in\mathcal H$. If $h=0$, this guess produces only the empty candidate. Otherwise,

\[
h\leq\min\!\left\{m,\ 1+\log_{1+\epsilon}\frac{(1+\epsilon)m}{\epsilon}\right\}
=O\!\left(\frac{\log m}{\epsilon}\right).
\]

For the last bound, use $h\leq m$ when $m<1/\epsilon$ and the logarithmic bound otherwise.

Set $\Delta=\epsilon\mathcal O/h$. Guess a nonnegative integer tuple $(k_i)_{i\in\mathcal H}$ satisfying

\[
\sum_{i\in\mathcal H}k_i\leq\frac{(1+\epsilon)h}{\epsilon}.
\]

For each profit level $i$, sort its bins by non-decreasing capacity and select the shortest prefix whose rounded profit is at least $k_i\Delta$. Equivalently, select

\[
\ell_i=\left\lceil\frac{k_i\Delta}{P_i}\right\rceil
\]

bins, with $\ell_i=0$ when $k_i=0$. If a profit level contains fewer than $\ell_i$ bins, skip the tuple because this indicates that the guess is incorrect. Denote the union of the selected prefixes by $\widehat B$.

By stars-and-bars method, the number of tuples for one $\mathcal O$ value is at most
\[
\binom{\left\lfloor (1+\epsilon)h/\epsilon\right\rfloor+h}{h}
\leq 2^{O(h/\epsilon)}
=m^{O(\epsilon^{-2})}.
\]

\begin{lemma}\label{lemma:1}
For a correct guess $\mathcal O$, the guessing procedure contains a jointly coverable candidate $\widehat B$ whose total rounded profit satisfies
\[
\widetilde p(\widehat B)
\geq(1-3\epsilon)\OPT.
\]
\end{lemma}

\begin{proof}

Fix an optimal covering and let $B^*$ be the bins it covers that survive the profit filtering. Its surviving original profit is at least $\OPT-\epsilon\mathcal O$, so

\[
Q:=\sum_{b\in B^*}\widetilde p(b)
\geq\frac{\OPT-\epsilon\mathcal O}{1+\epsilon}.
\]

Let $r_i$ be the number of bins at profit level $i$ in $B^*$, and choose

\[
k_i=\left\lfloor\frac{r_i P_i}{\Delta}\right\rfloor.
\]

This tuple is among the possible guesses, because

\[
\sum_i k_i\leq\frac{Q}{\Delta}
\leq\frac{\OPT}{\Delta}
\leq\frac{(1+\epsilon)h}{\epsilon}.
\]

Moreover, $k_i\Delta\leq r_i P_i$, and hence $\ell_i=\lceil k_i\Delta/P_i\rceil\leq r_i$. The selected $\ell_i$ smallest-capacity bins at profit level $i$ can be matched, in capacity order, to the $\ell_i$ smallest-capacity bins at the same profit level in $B^*$. Each selected bin has capacity no greater than its matched bin. Reusing the corresponding bundles from the fixed optimal covering therefore covers all selected bins, and no item is reused. Thus this tuple is not skipped and its candidate $\widehat B$ is jointly coverable.

Finally, $\ell_i P_i\geq k_i\Delta>r_i P_i-\Delta$, so the loss of rounded profit is at most $h\Delta=\epsilon\mathcal O$. Consequently,

\[
\widetilde p(\widehat B)
\geq Q-\epsilon\mathcal O
\geq\frac{\OPT-\epsilon\mathcal O}{1+\epsilon}-\epsilon\mathcal O
\geq\left(\frac{1-\epsilon}{1+\epsilon}-\epsilon\right)\OPT
\geq(1-3\epsilon)\OPT.
\]

This proves the lemma.

\end{proof}

Thus, for a correct guess of the optimal value, the guessing procedure contains a jointly coverable candidate with the required rounded profit.

\subsection{Double-decrease covering}\label{sec:s3-3}

Given an instance $(B,I)$, the Double-Decrease Covering algorithm sorts both the bins by capacity and the items by size in non-increasing order. It assigns the largest remaining items, one at a time, to the largest remaining bin until that bin is covered. It then processes the next bin in the same way. The algorithm stops when all bins are covered or no items remain.

Sort $B$ by non-increasing capacity. Let $B_1$ contain the bins in odd positions and $B_2$ the bins in even positions.

\begin{lemma}\label{lemma:2}
If an instance $(B,I)$ admits a feasible solution covering every bin in $B$, then, for each $i\in\{1,2\}$, Double-Decrease Covering covers every bin in $B_i$ when run on $(B_i,I)$.
\end{lemma}

\begin{proof}

The assertion is immediate if $B$ is empty. Otherwise, write the bins as $b_1,\ldots,b_m$ with $c(b_1)\geq\cdots\geq c(b_m)$. Fix a covering of all bins and add any unused items to one of its bundles. Let $L_1\geq\cdots\geq L_m$ be the bundle sizes in non-increasing order. Then
\[
\sum_{j=1}^mL_j=\sum_{a\in I}s(a),
\qquad L_j\geq c(b_j)\quad\text{for every }j\in[m].
\]
The latter inequality holds because the covering has at least $j$ bundles of size at least $c(b_j)$.

First run Double-Decrease Covering on the odd-position bins $b_1,b_3,b_5,\ldots$. Let $P_k$ be the total size of the items used after covering the first $k$ of these bins, and set $P_0=0$. We prove inductively that every step succeeds and that, whenever $2k\leq m$,
\begin{equation}\label{eq:prefix-invariant}
P_k\leq\sum_{j=1}^{2k}L_j.
\end{equation}
Suppose that the first $k-1$ steps have succeeded. The remaining items have total size at least
\[
\sum_{j=1}^mL_j-P_{k-1}
\geq\sum_{j=2k-1}^mL_j
\geq L_{2k-1}
\geq c(b_{2k-1}),
\]
where the empty prefix sum is zero when $k=1$. Thus the next odd-position bin $b_{2k-1}$ can be covered.

If $2k\leq m$, let $x$ be the size of the last item placed in this bin. When $x\leq L_{2k}$, the size placed before this last item is strictly less than $c(b_{2k-1})$, so
\[
P_k<P_{k-1}+c(b_{2k-1})+x
\leq\sum_{j=1}^{2k}L_j.
\]
When $x>L_{2k}$, every item used so far has size at least $x$, because the algorithm takes items in non-increasing order. In the fixed covering, all these items must therefore lie in the first $2k-1$ bundles; each other bundle has total size at most $L_{2k}<x$. Hence
\[
P_k\leq\sum_{j=1}^{2k-1}L_j
\leq\sum_{j=1}^{2k}L_j.
\]
This proves the invariant and covers all odd-position bins. If $m$ is odd, the last bin is covered by the remaining-size argument, without needing an invariant after that step.

Finally, $c(b_{2k})\leq c(b_{2k-1})$ for every even-position bin, and $B_2$ has the same number of bins as $B_1$ or one fewer. Run the algorithm on $B_2$ using the same item order. Inductively, it finishes its $k$-th bin no later in this order than the odd-position run finishes its $k$-th bin: if the even-position run finished its previous bin no later, the items available up to the end of the $k$-th odd bundle contain that entire bundle, whose size is at least $c(b_{2k-1})\geq c(b_{2k})$. Thus the even-position run also covers every bin.

\end{proof}

\begin{lemma}\label{lemma:3}
If an instance $(B,I)$ admits a feasible solution covering every bin in $B$, then a feasible solution of profit at least $p(B)/2$ can be found in polynomial time.
\end{lemma}

\begin{proof}

For any set of bins $S\subseteq B$, write $p(S)=\sum_{b\in S}p(b)$. Since $B_1$ and $B_2$ form a partition of $B$,

\[
p(B_1)+p(B_2)=p(B).
\]

Choose $r\in\{1,2\}$ such that $p(B_r)=\max\{p(B_1),p(B_2)\}$. Then

\[
p(B_r)\geq\frac{p(B_1)+p(B_2)}{2}=\frac{p(B)}{2}.
\]

By Lemma~\ref{lemma:2}, Double-Decrease Covering on $(B_r,I)$ covers every bin in $B_r$. Return this assignment, leaving the bins in $B\setminus B_r$ empty and any unused items unassigned. Each item is assigned at most once, so this is a feasible solution for the original instance, and its profit is at least $p(B)/2$.

The algorithm sorts the bins and items once, computes the two profit sums, and runs Double-Decrease Covering only for the more profitable group. Its running time is $O(m\log m+n\log n+m+n) = O(m \log m + n \log n)$.

\end{proof}

\begin{proof}[Proof of Theorem~\ref{theorem:1}]

If $\epsilon\geq1/2$, the empty solution already satisfies the claimed guarantee. Hence assume $0<\epsilon<1/2$ and set
\[
\delta_1=\frac{2\epsilon}{3}\in(0,1/3).
\]
Run the guessing procedure with internal accuracy $\delta_1$ in place of $\epsilon$. The guesses can be handled deterministically by enumerating all their possibilities: there are $O(\delta_1^{-1}\log m)$ possible values of $\mathcal O$ and at most $m^{O(\delta_1^{-2})}$ possible tuples for each value. For every such pair, construct the candidate $\widehat B$ as described above. Sort its bins by non-increasing capacity, partition them into odd and even positions, and choose the part having larger total rounded profit. Run Double-Decrease Covering on this part and the original item set $I$.

An incorrect guess may produce a candidate that is not jointly coverable. In that case the algorithm may stop before covering all bins of the chosen part; retain only the bins it actually covers and leave any remaining items unassigned. This still gives a feasible solution. Evaluate every resulting solution using the original profits and return the most profitable one. Thus the algorithm does not require a feasibility test for the guessed candidates.

By Lemma~\ref{lemma:1}, at least one enumerated candidate $\widehat B$ is jointly coverable and has rounded profit at least $(1-3\delta_1)\OPT$. Apply Lemma~\ref{lemma:3} to this candidate with its rounded profits. For this iteration, Double-Decrease Covering covers the entire chosen part and obtains rounded profit at least $\widetilde p(\widehat B)/2$. Since original profits are no smaller than rounded profits, the solution returned by the algorithm satisfies
\[
\ALG\geq\frac12\widetilde p(\widehat B)
\geq\frac{1-3\delta_1}{2}\OPT
=\left(\frac12-\epsilon\right)\OPT.
\]
Therefore, the algorithm is a $(1/2-\epsilon)$-approximation.

For the running time, there are $O(\delta_1^{-1}\log m)$ guesses for $\mathcal O$. For each guess, the number of nonempty profit levels is $h=O(\delta_1^{-1}\log m)$, and the number of tuples is at most
\[
2^{O(h/\delta_1)}=m^{O(\delta_1^{-2})}.
\]
Constructing a candidate, choosing its more profitable part, and running Double-Decrease Covering require at most $O(m\log m+n\log n+m+n)$ arithmetic operations per tuple. Profit rounding and the required exact arithmetic have polynomial bit complexity in the input length and the accuracy parameter. Since
\[
\frac1{\delta_1^2}=\frac{9}{4\epsilon^2}=O(\epsilon^{-2}),
\]
the total running time is $m^{O(\epsilon^{-2})}\operatorname{poly}(L)$, where $L$ is the input encoding length.

\end{proof}

\section{An asymptotic \texorpdfstring{$PTAS$}{PTAS}}\label{sec:s4}

The asymptotic $PTAS$ uses the first two stages of the $(1/2-\epsilon)$-approximation algorithm: guessing the optimal value and guessing candidates after geometric profit rounding. For a correct guess, the parity-based covering step is replaced by the procedure developed in this section, which loses only an $\epsilon$-fraction of the optimal profit plus an additive $O(\epsilon^{-3})P_{\max}$ term.

\subsection{Rounding bin capacities}\label{sec:s4-1}

For each nonempty profit level $i$, let $m_i$ be the number of selected bins at that level. Sort these bins by non-increasing capacity and partition them into consecutive groups of size $g_i=\lceil\epsilon m_i\rceil$, except that the last group may be smaller. The $j$-th group is called type $j$ of profit level $i$. Round the capacity of every bin in a type up to the maximum original capacity within that type. Then discard type $1$, which contains the largest-capacity bins, from every profit level. 

Former geometric profit rounding partitions the selected bins into profit levels indexed by $i$. Within each profit level, harmonic grouping by capacity produces $O(1/\epsilon)$ types indexed by $j$. Discarding the first type at every profit level preserves joint coverability after capacity rounding while incurring only a controlled additive loss. The following lemma shows that this operation preserves joint coverability of the retained rounded bins and bounds the lost profit.

\begin{lemma}\label{lemma:4}
Suppose that the selected bins are jointly coverable before capacity rounding. After rounding capacities within each type and discarding type $1$ of every profit level, the retained rounded bins remain jointly coverable, and the total rounded profit removed is at most $\epsilon\OPT+O(\epsilon^{-1})P_{\max}$.
\end{lemma}

\begin{proof}

Assume $0<\epsilon\leq1$. Let $\mathcal B$ be the selected set of bins before capacity rounding. Throughout this step, profits refer to the values obtained from the preceding geometric profit rounding. For each nonempty profit level $i$, let $P_i$ be its common rounded profit and let $m_i$ be its number of selected bins. Since $\mathcal B$ is jointly coverable, its total rounded profit satisfies

\[
\sum_i m_iP_i\leq\OPT.
\]

Write the sets of bins of types at profit level $i$ as $G_{i,1},\ldots,G_{i,r_i}$, in non-increasing order of their original capacities. Each type has $g_i=\lceil\epsilon m_i\rceil$ bins, except possibly the last type. For $b\in G_{i,j}$, denote its rounded capacity by
\[
\widehat c(b)=\max_{b'\in G_{i,j}}c(b').
\]

First, consider feasibility. Fix a covering of $\mathcal B$ before capacity rounding, and let $I(b)$ be the bundle assigned to bin $b$ in this covering. These bundles are pairwise disjoint. For each $j\geq2$, the preceding type $G_{i,j-1}$ is full and $|G_{i,j}|\leq g_i$, so there is an injection

\[
\phi_{i,j}:G_{i,j}\longrightarrow G_{i,j-1}.
\]

Because the bins were sorted by non-increasing capacity, every bin in $G_{i,j-1}$ has original capacity at least the maximum original capacity in $G_{i,j}$. Consequently, assigning the original bundle $I(\phi_{i,j}(b))$ to a retained bin $b\in G_{i,j}$ gives

\[
\sum_{a\in I(\phi_{i,j}(b))}s(a)
\geq c(\phi_{i,j}(b))
\geq \widehat c(b).
\]

The injections for distinct pairs $(i,j)$ have images in distinct types. Hence every original bundle is used at most once, and all retained bins are covered simultaneously without reusing any item. 

It remains to bound the profit loss. Capacity rounding does not change profits, so only the discarded type $1$ at each profit level contributes to the loss. Since $|G_{i,1}|\leq g_i\leq\epsilon m_i+1$, the total rounded profit removed is at most

\[
R =\sum_i P_i|G_{i,1}| \leq \sum_i P_i(\epsilon m_i+1) = \epsilon\sum_i m_iP_i+\sum_iP_i \leq \epsilon\OPT+\sum_iP_i.
\]

The distinct rounded profits $P_i$ belong to the geometric sequence $\frac{\epsilon\mathcal O}{m}(1+\epsilon)^i$, and each is at most $P_{\max}$. Summing downward from the largest nonempty profit level therefore yields

\[
\sum_iP_i
\leq P_{\max}\sum_{a=0}^{\infty}(1+\epsilon)^{-a}
=\frac{1+\epsilon}{\epsilon}P_{\max}
\leq\frac{2}{\epsilon}P_{\max}.
\]

This estimate also applies when an entire profit level is discarded. Thus the retained rounded bins are jointly coverable and

\[
R\leq\epsilon\OPT+O(\epsilon^{-1})P_{\max},
\]

as claimed.

\end{proof}

For every profit level $i$ and type $j$, including the discarded type $1$, let $B_{i,j}$ denote the corresponding set of bins. All bins in $B_{i,j}$ have rounded profit $p_{i,j}=\frac{\epsilon\mathcal O}{m}(1+\epsilon)^i$ and rounded capacity $c_{i,j}$. Let $b_{i,j}=|B_{i,j}|$.

\subsection{Global LP}\label{sec:s4-2}

Let $\mathcal T$ be the set of index pairs $(i,j)$ corresponding to retained nonempty types, where $i$ is the profit level and $j$ is the type within that level. Thus, type $1$ of every profit level is excluded from $\mathcal T$. For each $(i,j)\in\mathcal T$, define the family of configurations

\[
\mathcal C_{i,j}=\left\{C\subseteq[n]:\sum_{t\in C}s(a_t)\geq c_{i,j}\right\}.
\]

Let $x_{i,j,C}$ denote the fractional number of bins of type $j$ at profit level $i$ that are covered by configuration $C$. The global configuration LP is

\[
\begin{aligned}
\max\quad
&\sum_{(i,j)\in\mathcal T}p_{i,j}
  \sum_{C\in\mathcal C_{i,j}}x_{i,j,C}\\
\text{s.t.}\quad
&\sum_{(i,j)\in\mathcal T}
  \sum_{\substack{C\in\mathcal C_{i,j}\\t\in C}}x_{i,j,C}
  \leq1
  &&\forall t\in[n],\\
&\sum_{C\in\mathcal C_{i,j}}x_{i,j,C}
  \leq b_{i,j}
  &&\forall(i,j)\in\mathcal T,\\
&x_{i,j,C}\geq0
  &&\forall(i,j)\in\mathcal T,\ C\in\mathcal C_{i,j}.
\end{aligned}
\]

Above linear programming has exponential number of variables because there are exponential number of configurations. However, we can select polynomial number of configurations to cover bins, lossing at most $\epsilon$ fraction of total rounding profits.

\begin{lemma}\label{lemma:5}
We can find a triple-tuple set $\mathcal F$ whose cardinality $\| \mathcal F \|$ is polynomial in input an $1/ \epsilon$, satisfying the value $OPT_{\widehat{LP}}$ of optimal solution of $\widehat{LP}$

$$
\begin{aligned}
\max\quad
&\sum_{(i,j)\in\mathcal T}p_{i,j}
  \sum_{C: (i, j, C) \in \mathcal F} x_{i,j,C}\\
\text{s.t.}\quad
&\sum_{(i,j)\in\mathcal T}
  \sum_{\substack{C: (i, j, C) \in \mathcal F\\t\in C}}x_{i,j,C}
  \leq1
  &&\forall t\in[n],\\
&\sum_{C: (i, j, C) \in \mathcal F}x_{i,j,C}
  \leq b_{i,j}
  &&\forall(i,j)\in\mathcal T,\\
&x_{i,j,C}\geq0
  &&\forall(i,j)\in\mathcal T,\ (i, j, C) \in \mathcal F.
\end{aligned}
$$

at least $(1 - \epsilon) OPT_{LP}$, where $OPT_{LP}$ is the value of optimal solution of original linear programming.

\end{lemma}

\begin{proof}

Let $0<\epsilon<1$, and write $OPT_{LP}$ for the optimum of the full configuration LP. Types with nonpositive profit or capacity greater than $\sum_t s(a_t)$ may be ignored without changing this optimum. If no types remain, take $\mathcal F=\varnothing$. Otherwise, let
\[
P=\max_{(i,j)\in\mathcal T}p_{i,j},
\qquad W=\sum_{(i,j)\in\mathcal T}b_{i,j}p_{i,j}.
\]
Every remaining type can be covered individually, so assigning one configuration to a highest-profit type shows that
\[
0<P\leq OPT_{LP}\leq W\leq mP.
\]
We do not assume that all retained bins can be covered simultaneously, and hence do not assume that $OPT_{LP}=W$.

Associate variables $u_t$ with the item constraints and $v_{i,j}$ with the bin-count constraints. The full dual is
\[
\begin{aligned}
\min\quad &F(u,v):=\sum_{t=1}^n u_t+
  \sum_{(i,j)\in\mathcal T}b_{i,j}v_{i,j}\\
\text{s.t.}\quad
&\sum_{t\in C}u_t+v_{i,j}\geq p_{i,j}
&&\forall(i,j)\in\mathcal T,\ C\in\mathcal C_{i,j},\\
&u,v\geq0.
\end{aligned}
\]
It is feasible, for example at $u=0$, $v_{i,j}=p_{i,j}$, and its optimum equals $OPT_{LP}$ by strong duality.

First, we describe an approximate separation oracle. Set $\alpha=1+\epsilon/4$. For a nonnegative candidate $(u,v)$ and each type $(i,j)$, define
\[
\kappa_{i,j}(u)=\min_{C\in\mathcal C_{i,j}}\sum_{t\in C}u_t.
\]
The $FPTAS$ for Minimum Knapsack~\cite{bentz-lebodic-2016}, with accuracy $\epsilon/4$, returns a covering configuration $\widehat C$ with actual cost
\[
\kappa_{i,j}(u)\leq\widehat\kappa_{i,j}
:=\sum_{t\in\widehat C}u_t
\leq\alpha\kappa_{i,j}(u).
\]
Zero-cost items are included first; if they already cover the demand, the minimum cost is zero, and otherwise the residual instance is passed to the $FPTAS$. If $\widehat\kappa_{i,j}+v_{i,j}<p_{i,j}$, return the corresponding genuinely violated configuration constraint. If no type yields such a constraint, then
\[
\alpha\kappa_{i,j}(u)+v_{i,j}
\geq\widehat\kappa_{i,j}+v_{i,j}
\geq p_{i,j}
\qquad\forall(i,j)\in\mathcal T.
\]
Consequently, $(\alpha u,v)$ is feasible for the full dual and has objective value at most $\alpha F(u,v)$. Thus the oracle either produces a valid violated constraint or certifies the feasibility of this scaled point.

We next give a bounded ellipsoid procedure for an arbitrary positive budget $\Gamma$. Let
\[
d=n+|\mathcal T|,
\qquad A=n+\sum_{(i,j)\in\mathcal T}b_{i,j},
\qquad R=\Gamma\sqrt d,
\qquad r=\frac{\epsilon\Gamma}{16A}.
\]
Start from the ball of radius $R$ centered at the origin. Since every objective coefficient is at least one, this ball contains every nonnegative point with $F(u,v)\leq\Gamma$. At each center, first check nonnegativity and the budget constraint and use a violated one as a cut if necessary. Otherwise, call the approximate oracle. If it certifies scaled feasibility, terminate this run; the resulting full dual solution proves
\[
OPT_{LP}\leq\alpha\Gamma.
\]
If it returns a violated configuration constraint, use that constraint for the next cut and record its triple $(i,j,C)$ in $\mathcal F_\Gamma$. Record the original configuration constraint, rather than a weakened central-cut inequality used by the ellipsoid update.

If the procedure does not terminate in this way, perform
\[
N=O\!\left(d^2\log\frac Rr\right)
=O\!\left(d^2\log\frac{A\sqrt d}{\epsilon}\right)
\]
iterations, with the constant chosen so that the final ellipsoid has volume strictly smaller than a radius-$r$ ball. This follows from the standard central-cut volume reduction factor $\exp(-1/(2(d+1)))$; standard finite-precision updates preserve the bound, up to a constant factor in $N$, with polynomial bit complexity. At most one configuration is recorded per iteration, so $|\mathcal F_\Gamma|\leq N$.

Let $D_{\mathcal F_\Gamma}$ retain just the recorded configuration constraints and all nonnegativity constraints, with objective $F$. The auxiliary budget constraint is not part of this restricted dual. We claim that any run completing all $N$ iterations satisfies
\[
\operatorname{OPT}(D_{\mathcal F_\Gamma})
\geq(1-\epsilon/4)\Gamma.
\]
Suppose instead that the restricted dual admits a feasible vector $w^0=(u^0,v^0)$ with $F(w^0)\leq(1-\epsilon/4)\Gamma$. Consider the radius-$r$ ball centered at $w^0+2r\mathbf1$. Every point $w$ in this ball satisfies, coordinatewise,
\[
w^0+r\mathbf1\leq w\leq w^0+3r\mathbf1.
\]
All recorded configuration constraints have nonnegative coefficients, so every such $w$ satisfies these constraints and nonnegativity. Moreover, $A$ is the sum of the coefficients in $F$, and hence
\[
F(w)\leq F(w^0)+3rA
\leq(1-\epsilon/4)\Gamma+\frac{3\epsilon\Gamma}{16}
=(1-\epsilon/16)\Gamma<\Gamma.
\]
The entire ball therefore lies in the initial ellipsoid and satisfies every inequality used for cutting. It must remain inside every subsequent ellipsoid, contradicting the final volume bound. This proves the claim. The restricted dual is feasible at $u=0$, $v_{i,j}=p_{i,j}$ and bounded below, so its optimum is well defined.

It remains to choose a suitable budget without knowing $OPT_{LP}$. Run this procedure for every budget in the geometric grid
\[
\Gamma_k=\frac P2\alpha^k,
\qquad k\in\mathbb Z_{\geq0},\quad \Gamma_k\leq W.
\]
There are $O(\epsilon^{-1}\log(m+1))$ such budgets. For every run that completes all $N$ iterations, solve the explicit primal LP restricted to $\mathcal F_{\Gamma_k}$. Its dual is exactly $D_{\mathcal F_{\Gamma_k}}$, so its value is at least $(1-\epsilon/4)\Gamma_k$. Among these runs, return a set $\mathcal F$ with largest restricted primal value.

To show that a suitable run exists, let $\Gamma_*$ be the largest grid value strictly below $OPT_{LP}/\alpha$. This value exists because $P/2<OPT_{LP}/\alpha$. Its successor $\alpha\Gamma_*$ is still at most $W$, since it is strictly below $OPT_{LP}\leq W$. By maximality,
\[
\frac{OPT_{LP}}{\alpha^2}
\leq\Gamma_*<\frac{OPT_{LP}}{\alpha}.
\]
The run for $\Gamma_*$ cannot terminate with scaled feasibility, as that would imply $OPT_{LP}\leq\alpha\Gamma_*<OPT_{LP}$. It therefore completes all $N$ iterations. By the preceding claim and strong duality, the set returned by the algorithm satisfies
\[
\begin{aligned}
OPT_{\widehat{LP}}
&\geq(1-\epsilon/4)\Gamma_*\\
&\geq\frac{1-\epsilon/4}{(1+\epsilon/4)^2}OPT_{LP}\\
&\geq(1-\epsilon)OPT_{LP}.
\end{aligned}
\]
The last inequality holds for $0<\epsilon<1$.

For completeness, when the retained bins are known to be jointly coverable, $OPT_{LP}=W$ and the grid search can be replaced by a single run with $\Gamma=(1-\epsilon/2)W$. Scaled feasibility is impossible because $\alpha\Gamma<W$, and the restricted primal value is at least
\[
(1-\epsilon/4)(1-\epsilon/2)W\geq(1-\epsilon)W.
\]
This is the bounded ellipsoid procedure used later for a correctly guessed candidate.

Finally, $d\leq n+m$ and $A\leq n+m$, so the returned set has size
\[
|\mathcal F|
=O\!\left((n+m)^2\log\frac{n+m}{\epsilon}\right).
\]
Each ellipsoid iteration makes at most $|\mathcal T|$ $FPTAS$ calls. The grid contains polynomially many budgets, all with polynomial encoding length, and each restricted primal is an explicit LP of polynomial size. Hence the total running time is polynomial in the input encoding length and $1/\epsilon$. Solving the final restricted LP recovers the required primal solution; all omitted variables are set to zero, preserving every original resource constraint. A basic optimal solution uses at most $n+|\mathcal T|$ positive configuration variables.

\end{proof}

Let $\widetilde x$ denote a optimal solution of the polynomial-scale linear programming $\widehat{LP}$.

\subsection{Local LP for each profit level}\label{sec:s4-3}

In this subsection, assume $0<\epsilon<1/2$ and $1/\epsilon\in\mathbb Z$. For each retained profit level $i$, let $m_i=\sum_j b_{i,j}$ be the number of retained bins and let $K_i$ be the number of retained types. The capacity-grouping step gives $K_i\leq1/\epsilon$.

For every profit level $i$, define
\[
z_i=\sum_j\sum_{C\in\mathcal C_{i,j}}\widetilde x_{i,j,C},
\qquad
\alpha_{i,t}=\sum_j\sum_{\substack{C\in\mathcal C_{i,j}\\t\in C}}
\widetilde x_{i,j,C},
\qquad
F_i=\sum_{t=1}^n\alpha_{i,t}.
\]
Thus, $z_i$ is the fractional number of covered bins at profit level $i$, $\alpha_{i,t}$ is the total share of item $a_t$ used at that level, and $F_i$ is the total item share. The bin-count constraints imply $z_i\leq m_i$.

The construction distinguishes two cases. If $F_i\geq(1+1/\epsilon)m_i$, the shares are partitioned into large, middle, and small pools. If $F_i<(1+1/\epsilon)m_i$, all item shares are treated as large and processed together.

\paragraph{Case 1: $F_i\geq(1+1/\epsilon)m_i$.}

Sort the fractional item shares at profit level $i$ by non-increasing original size. Let $L$ consist of the first $m_i/\epsilon$ units of item share, let $M$ consist of the next $m_i$ units, and let $S$ contain the remaining share. If a boundary passes through an item share, split that share between the adjacent pools. This partition applies only to LP shares; the original items remain indivisible.

Partition $L$ into $H=1/\epsilon^2$ consecutive groups $L_1,\ldots,L_H$, each of total share $\epsilon m_i$. Let $v_h$ be the smallest original item size represented in $L_h$, and round every size in that group down to $v_h$. Define
\[
\mathcal A_i=\left\{q\in\mathbb Z_{\geq0}^{H}:\sum_h q_h\leq n\right\}.
\]
The number of such large-item configurations is $n^{O(H)}$, which is polynomial in the input size for fixed $\epsilon$.

For type $j$ and configuration $q\in\mathcal A_i$, define the residual demand
\[
d_{i,j,q}=\max\left\{0,c_{i,j}-\sum_h q_hv_h\right\}.
\]
The local LP is

\[
\begin{aligned}
\max\quad&\sum_j\sum_{q\in\mathcal A_i}y_{i,j,q}\\
\text{s.t.}\quad
&\sum_j\sum_{q\in\mathcal A_i}q_hy_{i,j,q}\leq\epsilon m_i
&&h=1,\ldots,H,\\
&\sum_{q\in\mathcal A_i}y_{i,j,q}\leq b_{i,j}
&&\text{for every retained type }j,\\
&\sum_j\sum_{q\in\mathcal A_i}d_{i,j,q}y_{i,j,q}\leq V_i,\\
&y_{i,j,q}\geq0
&&\text{for every }j,\ q\in\mathcal A_i.
\end{aligned}
\]

Let $\lambda^S_{i,t}$ be the share of original item $a_t$ belonging to $S$ at profit level $i$, so $0\leq\lambda^S_{i,t}\leq\alpha_{i,t}$. Its available small-item volume is
\[
V_i=\sum_{t=1}^n s(a_t)\lambda^S_{i,t}.
\]

For fixed $\epsilon$, the local LP has polynomially many variables and constraints and can therefore be solved in polynomial time. Let $\widetilde y$ be a basic optimal solution.

Round each $\widetilde y_{i,j,q}$ down to $\lfloor\widetilde y_{i,j,q}\rfloor$. These integers specify configuration multiplicities; the global matching step below realizes them using distinct original items.

\begin{lemma}\label{lemma:6}
In the case $F_i\geq(1+1/\epsilon)m_i$, let $\widetilde y$ be a basic optimal solution of the local LP\@. Then

\[
\sum_j\sum_{q\in\mathcal A_i}\lfloor\widetilde y_{i,j,q}\rfloor
\geq(1-\epsilon)z_i-\epsilon m_i-(H+K_i+1)
\geq z_i-2\epsilon m_i-O(1/\epsilon^2).
\]

\end{lemma}

\begin{proof}
Fix a profit level $i$ in the case $F_i\geq(1+1/\epsilon)m_i$. We first construct a feasible solution of the local LP with value at least $(1-\epsilon)z_i-\epsilon m_i$, and then bound the loss from rounding a basic optimal solution.

View the global LP solution restricted to profit level $i$ as a weighted collection of configurations with total weight $z_i$. Refine their weights, if necessary, so that each item occurrence is labelled as belonging to $M$, $S$, or one of the groups $L_1,\ldots,L_H$. This refinement only splits configuration weights and preserves all item shares and all totals for each type $j$. It is used solely for the existence argument; the algorithm obtains its solution by solving the explicit local LP\@. Sizes remain unchanged until the group-shifting step.

First reserve the middle items. Multiply every configuration weight by $1-\epsilon$, losing $\epsilon z_i$ units of bin weight. Since the original large-item pool has total share $m_i/\epsilon$, this releases large-item share

\[
\epsilon\cdot\frac{m_i}{\epsilon}=m_i.
\]

The remaining configurations use middle-item share $(1-\epsilon)m_i\leq m_i$. Replace all these middle-item occurrences by the released large-item occurrences, refining weights further as needed to match their shares. Every large item is at least as large as every middle item, so each resulting pattern still covers its bin. The replacement is one-for-one, does not exceed any available large-item share, and leaves the entire middle-item pool unused. The resulting patterns have total weight $(1-\epsilon)z_i$ and use only $L$ and $S$.

Next discard every resulting pattern that contains an occurrence from $L_1$, the largest large-item group. For a pattern $Q$, let $w_Q$ be its weight and let $N_1(Q)$ count its occurrences from $L_1$. The total discarded weight is at most

\[
\sum_{Q:N_1(Q)\geq1}w_Q
\leq\sum_QN_1(Q)w_Q
\leq\epsilon m_i,
\]

because the total available share of $L_1$ is $\epsilon m_i$. Thus the surviving patterns have total weight at least

\[
(1-\epsilon)z_i-\epsilon m_i.
\]

For each $h=2,\ldots,H$, replace the surviving occurrences from $L_h$ by rounded occurrences from $L_{h-1}$. This is possible because the total used share of $L_h$ is at most $\epsilon m_i$, equal to the supply of $L_{h-1}$, and the ordering of the groups gives

\[
v_{h-1}=\min_{a\in L_{h-1}}s(a)
\geq\max_{a\in L_h}s(a).
\]

Each rounded group supplies only the group immediately following it, so all rounded large-item supply constraints are respected. This replacement never decreases the size supplied to a surviving bin. All replacements preserve the number of item occurrences in each pattern, so its large-item counts form an integer configuration $q\in\mathcal A_i$, with $\sum_h q_h\leq n$.

Aggregate the weights of the surviving patterns by type $j$ and rounded large-item configuration $q$, obtaining variables $y'_{i,j,q}$. Type totals do not increase, so $\sum_q y'_{i,j,q}\leq b_{i,j}$. The group-shifting construction gives $\sum_{j,q}q_hy'_{i,j,q}\leq\epsilon m_i$ for every $h$. Moreover, a surviving pattern of type $j$ with large-item configuration $q$ still covers its bin together with its original small-item occurrences. Its small-item volume is therefore at least

\[
d_{i,j,q}=\max\!\left\{0,c_{i,j}-\sum_h q_hv_h\right\}.
\]

No new small-item share is introduced, so summing these residual demands over all surviving patterns gives $\sum_{j,q}d_{i,j,q}y'_{i,j,q}\leq V_i$. Hence $y'$ is feasible for the local LP, and optimality of $\widetilde y$ implies

\[
\sum_{j,q}\widetilde y_{i,j,q}
\geq\sum_{j,q}y'_{i,j,q}
\geq(1-\epsilon)z_i-\epsilon m_i.
\]

It remains to round the configuration multiplicities. The local LP has $H$ large-item supply constraints, $K_i$ bin-count constraints, and one small-item volume constraint. A basic optimal solution therefore has at most $H+K_i+1$ positive variables. Rounding each variable down preserves every constraint, since all resource coefficients are nonnegative, and loses less than one unit for each positive variable. Consequently,

\[
\begin{aligned}
\sum_{j,q}\lfloor\widetilde y_{i,j,q}\rfloor
&\geq\sum_{j,q}\widetilde y_{i,j,q}-(H+K_i+1)\\
&\geq(1-\epsilon)z_i-\epsilon m_i-(H+K_i+1).
\end{aligned}
\]

Finally, $z_i\leq m_i$, $H=1/\epsilon^2$, and $K_i\leq1/\epsilon$, so

\[
\sum_{j,q}\lfloor\widetilde y_{i,j,q}\rfloor
\geq z_i-2\epsilon m_i-O(1/\epsilon^2).
\]

\end{proof}

\paragraph{Case 2: $F_i<(1+1/\epsilon)m_i$.}
Treat all available item shares as large, so no middle or small pool is required. The proof then proceeds using the same grouping-and-shifting idea as in Case~1, with the following simplified local LP.

We sort all shares by non-increasing original size and partition them into consecutive groups of total share $\epsilon m_i$, except that the last group may be smaller. Write $H_i$ for the number of nonempty groups, $A_{i,h}$ for the actual total share of group $h$, and $v_{i,h}$ for its smallest original item size. Then

\[
H_i\leq\epsilon^{-2}+\epsilon^{-1},
\qquad 0<A_{i,h}\leq\epsilon m_i,
\]

and every group other than the last has total share exactly $\epsilon m_i$.

For type $j$ at profit level $i$, let

\[
\mathcal A^{\mathrm{cov}}_{i,j}
=\left\{q\in\mathbb Z_{\geq0}^{H_i}:
\sum_h q_h\leq n,\quad
\sum_h q_hv_{i,h}\geq c_{i,j}\right\}.
\]

The following local LP uses only configurations whose rounded large items cover the corresponding type:

\[
\begin{aligned}
\max\quad&\sum_j\sum_{q\in\mathcal A^{\mathrm{cov}}_{i,j}}y_{i,j,q}\\
\text{s.t.}\quad&\sum_j\sum_{q\in\mathcal A^{\mathrm{cov}}_{i,j}}q_hy_{i,j,q}\leq A_{i,h}
&&h=1,\ldots,H_i,\\
&\sum_{q\in\mathcal A^{\mathrm{cov}}_{i,j}}y_{i,j,q}\leq b_{i,j}
&&\text{for every retained type }j,\\
&y_{i,j,q}\geq0
&&\text{for every }j,\ q\in\mathcal A^{\mathrm{cov}}_{i,j}.
\end{aligned}
\]

\begin{lemma}\label{lemma:7}
Let $\widetilde y$ be a basic optimal solution of the local LP above. Then
\[
\sum_{j,q}\lfloor\widetilde y_{i,j,q}\rfloor
\geq z_i-\epsilon m_i-(H_i+K_i).
\]
\end{lemma}

\begin{proof}
View the global LP solution restricted to profit level $i$ as a weighted collection of configurations of total weight $z_i$. By splitting configuration weights if necessary, label every item occurrence by its large-item group while preserving all item shares and all totals for each type $j$.

Discard every weighted configuration containing an occurrence from group $1$. If $w_Q$ is the weight of a refined configuration $Q$ and $N_1(Q)$ is its number of group-$1$ occurrences, then
\[
\sum_{Q:N_1(Q)\geq1}w_Q
\leq\sum_QN_1(Q)w_Q
\leq A_{i,1}
\leq\epsilon m_i.
\]
Hence the surviving configurations have total weight at least $z_i-\epsilon m_i$.

For each $h=2,\ldots,H_i$, replace every surviving occurrence from group $h$ by a rounded occurrence from group $h-1$. Group $h-1$ is full, so its supply is $\epsilon m_i\geq A_{i,h}$. Moreover, the ordering by non-increasing size gives
\[
v_{i,h-1}\geq\max\{s(a_t):\text{a share of item }a_t\text{ lies in group }h\}.
\]
The replacement therefore preserves coverage and respects every group-supply constraint. Since each group supplies only its immediate successor, no supply is counted twice.

Aggregate the surviving configurations by type $j$ and their rounded count vector $q$. This yields a feasible solution of the local LP with objective value at least $z_i-\epsilon m_i$. Optimality of $\widetilde y$ gives
\[
\sum_{j,q}\widetilde y_{i,j,q}\geq z_i-\epsilon m_i.
\]
The LP has $H_i$ group-supply constraints and $K_i$ type-count constraints. A basic feasible solution therefore has at most $H_i+K_i$ positive variables. Rounding every positive variable down preserves feasibility and loses less than one unit per variable, which proves
\[
\sum_{j,q}\lfloor\widetilde y_{i,j,q}\rfloor
\geq z_i-\epsilon m_i-(H_i+K_i).
\]
\end{proof}

\subsection{Maximum matching in a bipartite graph}\label{sec:s4-4}

We construct one bipartite graph for all profit levels simultaneously. Its left side consists of the $n$ original items, denoted by $a_1,a_2,\ldots,a_n$; an original item appears only once, even if its global LP share is split among several levels. Its right side consists of item-demand slots. A slot requires one whole item, and a selected bin can create several slots.

To make the profit-level index explicit, write $\widetilde y_{i,j,q}$ for the local solution and set
\[
k_{i,j,q}=\lfloor\widetilde y_{i,j,q}\rfloor,
\qquad T_i=\sum_{j,q}k_{i,j,q},
\qquad D_{i,h}=\sum_{j,q}q_hk_{i,j,q}.
\]
Here $T_i\leq m_i$ is the number of selected bins, and $D_{i,h}$ is the integer number of large-item slots of group $h$ needed by their configurations. Each such slot is labelled with its target bin and its group. The bin-count constraints allow us to choose distinct actual bins of every type for these configurations.

Let $\lambda^{L_h}_{i,t}$, $\lambda^M_{i,t}$, and $\lambda^S_{i,t}$ denote the shares of original item $a_t$ in the corresponding pools of profit level $i$. For a profit level using only large items, the last two shares are zero. Define
\[
A_{i,h}=\sum_t\lambda^{L_h}_{i,t}.
\]
In the case with large, middle, and small pools, $H_i=H=\epsilon^{-2}$ and $A_{i,h}=\epsilon m_i$; for a profit level using only large items, use the actual group supplies defined above. The local supply constraints imply
\[
D_{i,h}\leq A_{i,h}.
\]
Moreover, the global item constraints give
\[
\sum_i\left(\sum_h\lambda^{L_h}_{i,t}
+\lambda^M_{i,t}+\lambda^S_{i,t}\right)
=\sum_i\alpha_{i,t}\leq1
\qquad\text{for every original item }a_t.
\]

For each $i,h$, create the large-item slots $D^L_{i,h,k}$, $k=1,\ldots,D_{i,h}$. Join $a_t$ to each of these slots whenever $\lambda^{L_h}_{i,t}>0$, and assign the fractional edge value
\[
f_{t,D^L_{i,h,k}}=\frac{\lambda^{L_h}_{i,t}}{A_{i,h}}.
\]
Groups with no required slots create no right vertices. Every neighbor of such a slot has original size at least the group's rounded size $v_{i,h}$.

For each profit level with a middle pool, create the slots $D^M_{i,k}$, $k=1,\ldots,m_i$. Join $a_t$ to each such slot whenever $\lambda^M_{i,t}>0$, and set
\[
f_{t,D^M_{i,k}}=\frac{\lambda^M_{i,t}}{m_i}.
\]
These slots reserve whole middle items for the subsequent filling step; they are not yet attached to individual bins.

For a profit level with a small pool, order its small-item shares by non-increasing original size. Place the shares consecutively on an interval of length $\sum_t\lambda^S_{i,t}$ and cut this interval at the integers. Create one slot $D^S_{i,k}$ for each full unit interval, so there are
\[
\ell_i=\left\lfloor\sum_t\lambda^S_{i,t}\right\rfloor
\]
such slots. The final interval of length less than one, if any, creates no slot. Let $\beta_{i,t,k}$ be the length of the overlap between item $a_t$'s share interval and the $k$-th full unit interval. Join $a_t$ to $D^S_{i,k}$ exactly when $\beta_{i,t,k}>0$, and set $f_{t,D^S_{i,k}}=\beta_{i,t,k}$. Then
\[
\sum_t\beta_{i,t,k}=1,
\qquad
\sum_{k=1}^{\ell_i}\beta_{i,t,k}\leq\lambda^S_{i,t}.
\]

\begin{lemma}\label{lemma:8}
The bipartite graph satisfies Hall's condition on its right side, and hence has a matching saturating all demand slots simultaneously across all profit levels.
\end{lemma}

\begin{proof}
Write $R$ for the right vertex set, and set $f_{t,r}=0$ for nonedges. Every large-item slot has total incident fractional value one, because
\[
\sum_t f_{t,D^L_{i,h,k}}
=\frac{\sum_t\lambda^{L_h}_{i,t}}{A_{i,h}}=1.
\]
The same is true for middle-item slots since $\sum_t\lambda^M_{i,t}=m_i$, and for small-item slots by the full-unit construction. Thus
\[
\sum_t f_{t,r}=1\qquad\text{for every }r\in R.
\]
On the item side, the total contribution of original item $a_t$ to large-item group $(i,h)$ is
\[
\sum_{k=1}^{D_{i,h}}f_{t,D^L_{i,h,k}}
=\frac{D_{i,h}}{A_{i,h}}\lambda^{L_h}_{i,t}
\leq\lambda^{L_h}_{i,t}.
\]
Its total contribution to the middle slots of profit level $i$ equals $\lambda^M_{i,t}$, and its contribution to that profit level's small slots is at most $\lambda^S_{i,t}$. Summing over all profit levels and roles therefore gives
\[
\sum_{r\in R}f_{t,r}
\leq\sum_i\left(\sum_h\lambda^{L_h}_{i,t}
+\lambda^M_{i,t}+\lambda^S_{i,t}\right)
\leq1.
\]

Let $Q\subseteq R$ be any subset of demand slots, possibly containing slots from several profit levels and roles, and let $N(Q)$ be its neighborhood among the original items. Nonnegativity of the edge values yields
\[
\begin{aligned}
|Q|
&=\sum_{r\in Q}\sum_{t:a_t\in N(Q)}f_{t,r}\\
&=\sum_{t:a_t\in N(Q)}\sum_{r\in Q}f_{t,r}\\
&\leq\sum_{t:a_t\in N(Q)}1
=|N(Q)|.
\end{aligned}
\]
This is Hall's condition for saturating the right side. In particular, it accounts for competition for the same original item between different profit levels, because there is only one left vertex per item.
\end{proof}

Run the Hopcroft-Karp algorithm to find a maximum-cardinality matching. The lemma guarantees that all right vertices are matched. Also, $|R|=\sum_t\sum_{r\in R}f_{t,r}\leq n$, so the graph has at most $2n$ vertices and $n^2$ edges and this step takes polynomial time. The matching assigns pairwise distinct original items to all slots, independently of how many nonempty profit levels there are.

\begin{lemma}\label{lemma:9}
The matched original items can realize the integer local configurations, with at most one selected bin discarded per profit level.
\end{lemma}

\begin{proof}
Fix one matching saturating all right vertices. Assign each item matched to a large-item slot to the bin specified by that slot. A bin of type $j$ with configuration $q$ receives large items of total size at least $\sum_h q_hv_{i,h}$. For a level using only large items, this already covers every selected bin by the definition of $\mathcal A^{\mathrm{cov}}_{i,j}$.

Consider a profit level $i$ with large, middle, and small pools. Let $\mathcal B_i$ be its $T_i$ selected bins, and let $\rho_b$ be bin $b$'s actual remaining demand after its matched large items have been placed. For a bin of type $j$ with configuration $q$,
\[
0\leq\rho_b\leq d_{i,j,q}.
\]
Since all $d_{i,j,q}$ are nonnegative, the local LP constraint and rounding down imply
\[
\sum_{b\in\mathcal B_i}\rho_b
\leq\sum_{j,q}d_{i,j,q}k_{i,j,q}
\leq\sum_{j,q}d_{i,j,q}\widetilde y_{i,j,q}
\leq V_i.
\]
If $T_i=0$ or all residual demands vanish, there is nothing further to prove. Otherwise $V_i>0$.

Let $\widehat S_i$ and $\widehat M_i$ be the actual items matched to the small and middle slots, respectively. In particular, $|\widehat M_i|=m_i$. Set
\[
\sigma_i=\max\{s(a_t):\lambda^S_{i,t}>0\}.
\]
We first show that
\[
\sum_{a\in\widehat S_i}s(a)\geq V_i-\sigma_i.
\]
For $k=1,\ldots,\ell_i$, let $U_k$ be the fractional volume in the $k$-th full small-item interval in the local LP , and let $U_{\ell_i+1}$ be the volume of the final incomplete interval, or zero if there is no such interval. When $\ell_i\geq1$, write $a_{t_k}$ for the item matched to the $k$-th small slot. The ordering of the intervals ensures that $s(a_{t_k})$ is at least the size of every item represented in the next interval. Since the next interval has total share at most one,
\[
s(a_{t_k})\geq U_{k+1}.
\]
It follows that
\[
\sum_{a\in\widehat S_i}s(a)
\geq\sum_{k=1}^{\ell_i}U_{k+1}
=V_i-U_1
\geq V_i-\sigma_i.
\]
If $\ell_i=0$, the whole small pool has total share less than one, so $V_i\leq\sigma_i$ and the same bound holds.

Every item represented in the middle pool has size at least $\sigma_i$, by the ordering used to form $L$, $M$, and $S$. Choose a smallest item $a_i^*$ in $\widehat M_i$ and add it to the filler pool
\[
\mathcal P_i=\widehat S_i\cup\{a_i^*\}.
\]
Its volume satisfies
\[
\sum_{a\in\mathcal P_i}s(a)
\geq V_i-\sigma_i+s(a_i^*)\geq V_i.
\]
Moreover, each of the remaining $m_i-1$ middle items has size at least every item in $\mathcal P_i$: it is no smaller than $a_i^*$, and all middle items are no smaller than all small items.

If $T_i=m_i$, discard any one selected bin and leave its assigned large items unused. If $T_i<m_i$, retain all selected bins. There are now at most $m_i-1$ bins to finish, and their total residual demand is still at most $V_i$. Process these bins in any order. While the current bin has positive residual demand, inspect any next item of $\mathcal P_i$. If its size does not exceed the residual demand, assign it to the bin and remove it from $\mathcal P_i$. Otherwise, assign an unused middle item from $\widehat M_i\setminus\{a_i^*\}$ to the bin and leave the inspected filler item for later bins. The middle item is at least as large as the inspected filler item, so it covers the remaining demand immediately.

The total filler volume is initially at least the sum of residual demands. Assigning a filler item decreases these two quantities by the same amount, and completing a bin with a middle item decreases only the residual-demand sum. This invariant ensures that a filler item exists whenever some positive residual demand remains. Each bin uses at most one of the remaining middle items, and there are at least as many such items as retained bins. Thus every retained bin is covered. All items are taken from disjoint sets supplied by the single global matching, so no original item is used twice, either within a level or across levels. Covering the rounded capacities also covers the corresponding original capacities.
\end{proof}

\begin{proof}[Proof of Theorem~\ref{theorem:2}]

Fix the desired accuracy $0<\epsilon<1$. Under the standing convention $1/\epsilon\in\mathbb Z$, set
\[
\delta_2=\frac{\epsilon}{7}.
\]
Then $1/\delta_2=7/\epsilon\in\mathbb Z$. Run all preceding steps with $\delta_2$ in place of their accuracy parameter $\epsilon$.

The guesses can be handled deterministically by enumerating all their possibilities, because the guessing procedure produces only $m^{O(\delta_2^{-2})}$ candidates. For each candidate, apply capacity grouping, discard type $1$ of every profit level, and attempt to construct the fractional global solution by the bounded ellipsoid procedure. A candidate with no retained bins contributes the empty covering. For any other candidate, let $W$ be its total retained rounded profit. If the approximate oracle certifies scaled feasibility under the budget $(1-\delta_2/2)W$, discard the candidate: the resulting feasible dual has value less than $W$, which is impossible for jointly coverable retained bins. Otherwise, after the prescribed polynomial number of iterations, solve the restricted primal on the recorded configurations. Discard the candidate if this primal value is below $(1-\delta_2)W$. For every remaining candidate, solve the appropriate local LP at each profit level, round down a basic optimal solution, and apply the global matching and filling procedures. Evaluate every resulting feasible covering using original profits and return the best one, with the empty covering included as a candidate.

This algorithm does not require an exact joint-coverability test. Even an incorrectly guessed candidate that passes the global LP step yields a feasible original covering: the restricted primal respects every item constraint, and the local-rounding and matching arguments require only this fractional feasibility. The joint-coverability assumption is needed to guarantee that at least one good candidate passes and has sufficiently high value.

By Lemma~\ref{lemma:1}, one enumerated candidate is jointly coverable and has total rounded profit $W_0$ satisfying
\[
(1-3\delta_2)\OPT\leq W_0\leq\OPT.
\]
Fix this candidate for the analysis. Let $\mathcal I_0$ be its nonempty profit levels before capacity grouping, and put
\[
S_P=\sum_{i\in\mathcal I_0}P_i.
\]
Since these distinct profits lie on a geometric grid of ratio $1+\delta_2$ and do not exceed $P_{\max}$,
\[
S_P\leq\frac{1+\delta_2}{\delta_2}P_{\max}
\leq\frac{2}{\delta_2}P_{\max}.
\]
Capacity grouping preserves joint coverability of the retained rounded bins and gives
\[
W\geq W_0-\delta_2 W_0-S_P,
\qquad 0\leq W\leq W_0\leq\OPT.
\]
If $W=0$, the empty covering has value at least $W-3\delta_2 W-C_{\delta_2} S_P$ for the nonnegative constant $C_{\delta_2}$ defined below, so the same final estimates apply. Assume henceforth that $W>0$. The global LP lemma ensures that this candidate passes the bounded ellipsoid procedure and supplies a feasible fractional solution with
\[
\sum_iP_i z_i\geq(1-\delta_2)W,
\qquad \sum_iP_i m_i=W,
\]
where these sums range over retained profit levels and $m_i$ now counts retained bins.

Let $N_i$ be the number of bins actually covered at retained profit level $i$. At a profit level with large, middle, and small pools, Lemmas~\ref{lemma:6} and~\ref{lemma:9} imply
\[
N_i\geq z_i-2\delta_2 m_i-(\delta_2^{-2}+\delta_2^{-1}+2).
\]
At a profit level using only large items, Lemma~\ref{lemma:7} gives
\[
N_i\geq z_i-\delta_2 m_i-(H_i+K_i),
\qquad H_i+K_i\leq\delta_2^{-2}+2\delta_2^{-1},
\]
and the matching step discards no bin. Thus both cases satisfy the uniform bound
\[
N_i\geq z_i-2\delta_2 m_i-C_{\delta_2},
\qquad C_{\delta_2}=\delta_2^{-2}+2\delta_2^{-1}+2.
\]
Since original profits are no smaller than rounded profits, the algorithm's returned value is at least the rounded profit of the covering obtained from this particular candidate. Consequently,
\[
\begin{aligned}
\ALG
&\geq\sum_iP_iN_i\\
&\geq\sum_iP_i z_i-2\delta_2\sum_iP_i m_i-C_{\delta_2} S_P\\
&\geq W-3\delta_2 W-C_{\delta_2} S_P\\
&\geq W_0-\delta_2 W_0-3\delta_2\OPT-(C_{\delta_2}+1)S_P\\
&\geq W_0-4\delta_2\OPT-(C_{\delta_2}+1)S_P\\
&\geq(1-7\delta_2)\OPT-(C_{\delta_2}+1)S_P\\
&\geq(1-7\delta_2)\OPT-O(\delta_2^{-3})P_{\max}.
\end{aligned}
\]
The additive loss is independent of the number of profit levels because $S_P=O(P_{\max}/\delta_2)$. Since $7\delta_2=\epsilon$ and $\delta_2=\epsilon/7$, the claimed approximation guarantee follows. If a jointly coverable candidate is supplied directly with geometrically rounded profits, the same calculation before the guessing loss gives $(1-4\delta_2)W_0-O(\delta_2^{-3})P_{\max}$.

For the running time, the guessing procedure produces $m^{O(\delta_2^{-2})}$ candidates. The global LP step makes polynomially many oracle calls and retains polynomially many configuration variables. Each local LP has at most $K_i n^{O(H_i)}$ configuration variables, where $H_i=O(\delta_2^{-2})$ in both cases, and can be solved in time polynomial in its explicit encoding length. A basic optimal solution can be obtained within the same bound. Constructing the global graph, finding its matching, and filling the bins also take polynomial time. All sizes, profits, shares, and LP coefficients have polynomial encoding length in the input and accuracy parameters. Combining these bounds gives
\[
(n+m)^{O(\delta_2^{-2})}\operatorname{poly}(L)
=(n+m)^{O(\epsilon^{-2})}\operatorname{poly}(L).
\]
This proves the theorem.

\end{proof}

\section{Conclusion}\label{sec:s5}

We improved the absolute approximation ratio for the Unit-supply Generalized Bin Covering Problem from $1/5$ to $(1/2-\epsilon)$ for any fixed $\epsilon>0$. Our first algorithm relies on a simple structural property. If we order a jointly coverable set of bins by non-increasing capacity, double-decrease covering succeeds on the odd-position bins and on the even-position bins in separate runs. Our second algorithm combines a global configuration LP, local LPs for individual profit levels, and a single bipartite matching to obtain $\ALG\geq(1-\epsilon)\OPT-D_\epsilon P_{\max}$, where $D_\epsilon=O(\epsilon^{-3})$.

Two questions remain open. It is unknown whether a polynomial-time algorithm achieve an absolute approximation ratio of $1/2$, saving an $\epsilon$ from our first algorithm. In Theorem~\ref{theorem:2}, the cubic dependence on $1/\epsilon$ comes from summing an additive loss of $O(\epsilon^{-2})$ bins per profit level with weights $P_i$ satisfying $\sum_i P_i=O(P_{\max}/\epsilon)$. It is also unknown whether one can reduce $D_\epsilon$ to $o(\epsilon^{-3})$ as $\epsilon\to0$ while retaining the factor $1-\epsilon$ and polynomial running time for each fixed $\epsilon>0$.

\section{AI statement}

The main body of our second algorithm is given by ChatGPT 6-Astra, and AI also assists us to write and revise the paper.


\begin{thebibliography}{99}

\bibitem{assmann1984dual}
Susan F. Assmann, David S. Johnson, Daniel J. Kleitman, and Joseph Y.-T. Leung.
\newblock On a dual version of the one-dimensional bin packing problem.
\newblock \emph{Journal of Algorithms}, 5(4):502--525, 1984.

\bibitem{csirik1999two}
J\'anos Csirik, J. B. G. Frenk, Martine Labb\'e, and Shuzhong Zhang.
\newblock Two simple algorithms for bin covering.
\newblock \emph{Acta Cybernetica}, 14(1):13--25, 1999.

\bibitem{csirik2001better}
J\'anos Csirik, David S. Johnson, and Claire Kenyon.
\newblock Better approximation algorithms for bin covering.
\newblock In \emph{Proceedings of SODA}, pages 557--566, 2001.

\bibitem{jansen2003afptas}
Klaus Jansen and Roberto Solis-Oba.
\newblock An asymptotic fully polynomial time approximation scheme for bin covering.
\newblock \emph{Theoretical Computer Science}, 306(1--3):543--551, 2003.

\bibitem{woeginger1999optimal}
Gerhard J. Woeginger and Guochuan Zhang.
\newblock Optimal on-line algorithms for variable-sized bin covering.
\newblock \emph{Operations Research Letters}, 25(1):47--50, 1999.

\bibitem{hellwig2012generalized}
Matthias Hellwig and Alexander Souza.
\newblock Approximation algorithms for generalized and variable-sized bin covering.
\newblock In \emph{Proceedings of APPROX/RANDOM}, volume 7408 of \emph{LNCS}, pages 194--205, 2012.

\bibitem{fukunaga2007bin}
Alex S. Fukunaga and Richard E. Korf.
\newblock Bin completion algorithms for multicontainer packing, knapsack, and covering problems.
\newblock \emph{Journal of Artificial Intelligence Research}, 28:393--429, 2007.

\bibitem{csirik2010sum}
J\'anos Csirik, Leah Epstein, Csan\'ad Imreh, and Asaf Levin.
\newblock On the sum minimization version of the online bin covering problem.
\newblock \emph{Discrete Applied Mathematics}, 158(13):1381--1393, 2010.

\bibitem{pruhs2007subset}
Kirk Pruhs and Gerhard J. Woeginger.
\newblock Approximation schemes for a class of subset selection problems.
\newblock \emph{Theoretical Computer Science}, 382(2):151--156, 2007.

\bibitem{bentz-lebodic-2016}
C\'edric Bentz and Pierre Le Bodic.
\newblock A note on \emph{Approximation schemes for a subclass of subset selection problems} and a faster $FPTAS$ for the minimum knapsack problem.
\newblock arXiv:1607.07950, 2016.

\bibitem{carr2000strengthening}
Robert D. Carr, Lisa K. Fleischer, Vitus J. Leung, and Cynthia A. Phillips.
\newblock Strengthening integrality gaps for capacitated network design and covering problems.
\newblock In \emph{Proceedings of SODA}, pages 106--115, 2000.

\bibitem{carnes2008primaldual}
Tim Carnes and David B. Shmoys.
\newblock Primal-dual schema for capacitated covering problems.
\newblock In \emph{Proceedings of IPCO}, pages 288--302, 2008.

\bibitem{krumke2013minimum}
Sven O. Krumke and Clemens Thielen.
\newblock The generalized assignment problem with minimum quantities.
\newblock \emph{European Journal of Operational Research}, 228(1):46--55, 2013.

\bibitem{bender2013constant}
Marco Bender, Clemens Thielen, and Stephan Westphal.
\newblock A constant factor approximation for the generalized assignment problem with minimum quantities and unit size items.
\newblock In \emph{Proceedings of MFCS}, volume 8087 of \emph{LNCS}, pages 135--145, 2013.

\bibitem{alon1998vectorcovering}
Noga Alon, Yossi Azar, J\'anos Csirik, Leah Epstein, Sergey V. Sevastianov, Arjen P. A. Vestjens, and Gerhard J. Woeginger.
\newblock On-line and off-line approximation algorithms for vector covering problems.
\newblock \emph{Algorithmica}, 21:104--118, 1998.

\bibitem{levin2024nearexact}
Asaf Levin.
\newblock The near exact bin covering problem.
\newblock \emph{Algorithmica}, 86(6):2041--2066, 2024.

\bibitem{gilmore1961cutting}
Paul C. Gilmore and Ralph E. Gomory.
\newblock A linear programming approach to the cutting-stock problem.
\newblock \emph{Operations Research}, 9(6):849--859, 1961.

\bibitem{karmarkar1982efficient}
Narendra Karmarkar and Richard M. Karp.
\newblock An efficient approximation scheme for the one-dimensional bin-packing problem.
\newblock In \emph{Proceedings of FOCS}, pages 312--320, 1982.

\bibitem{plotkin1995fractional}
Serge A. Plotkin, David B. Shmoys, and \'Eva Tardos.
\newblock Fast approximation algorithms for fractional packing and covering problems.
\newblock \emph{Mathematics of Operations Research}, 20(2):257--301, 1995.

\bibitem{grigoriadis1996coordination}
Michael D. Grigoriadis and Leonid G. Khachiyan.
\newblock Coordination complexity of parallel price-directive decomposition.
\newblock \emph{Mathematics of Operations Research}, 21(2):321--340, 1996.

\end{thebibliography}
\end{document}